\documentclass[%
 reprint,
 amsmath,amssymb,
 aps,
]{revtex4-2}

\usepackage{graphicx}
\usepackage{dcolumn}
\usepackage{bm}
\usepackage{slashed}
\usepackage{xcolor}
\begin{document}

\preprint{APS/123-QED}

\title{Is the Gertsenshtein Effect Supersymmetric ?}

\author{Oem Trivedi}
\affiliation{Department of Physics and Astronomy, Vanderbilt University, Nashville, TN, 37235, USA}
\email{Email: oem.trivedi@vanderbilt.edu}

\date{\today}

\begin{abstract}
We establish a supersymmetric counterpart of the Gertsenshtein effect, demonstrating that external magnetic fields can mediate photino–gravitino conversion within Maxwell–Einstein supergravity. In the coherent massless limit, this fermionic conversion exhibits the same leading probability as conventional photon–graviton conversion. Remarkably, supersymmetry breaking can destroy this correspondence, enabling regimes in which either conversion channel is suppressed or preferentially enhanced. Our findings reveal a previously unexplored connection between gravitational wave physics and supersymmetry, opening a new avenue for probing the supersymmetric sector through magnetic environments.
\end{abstract}
\maketitle

The Gertsenshtein effect, originally proposed in 1961 \cite{gertsenshtein1962wave}, describes the interconversion of electromagnetic and gravitational waves in the presence of an external magnetic field. The phenomenon originates from the coupling between electromagnetic fields and spacetime perturbations in general relativity, allowing photons to convert into gravitons and vice versa. Over the past six decades, considerable progress has been made in understanding this phenomenon, particularly concerning its oscillatory nature, dispersive effects, boundary conditions, and resonant enhancement. More recently, it has attracted renewed interest as a mechanism for investigating high frequency gravitational waves and fundamental interactions in strongly magnetized environments \cite{gert2,gert3,gert4,gert10,gert5,gert6,gert7,gert8,gert9}. Also in the last few decades, there has been considerable development towards theories of Quantum Gravity (QG). This has led to major cornerstone ideas in that direction, like holography \cite{holo1,holo2,holo3,holo4,holo5,holo6} and supersymmetry. The latter ,particularly, establishes a symmetry between bosonic and fermionic degrees of freedom and upon its promotion to a local symmetry, incorporates gravitation through supergravity \cite{sugra2,sugra3,sugra4,sugra5,sugra6,sugra7,sugra8}. Since the development of the first supergravity theories in 1976 \cite{sugra1}, supersymmetry has remained an important framework connecting gravitational and particle physics.
\\

This makes us ponder, whether there is a supersymmetric side to the Gertsenshtein effect as well? In particular, whether photons and gravitons possess a corresponding conversion channel involving their superpartners, photinos and gravitinos, and whether the two processes necessarily accompany one another remain interesting questions. In this letter, we investigate these possibilities within Maxwell-Einstein supergravity and establish the conditions under which bosonic and fermionic conversion can coexist, become suppressed, or occur independently.
\\
\\
We consider the simplest locally supersymmetric extension of Einstein-Maxwell theory, corresponding to four dimensional $\mathcal{N}=1$ supergravity coupled to a single Abelian vector multiplet, originally constructed in 1976 \cite{sugra1}. The gravitational multiplet consists of the vierbein and gravitino, $(e_{\mu}^{a},\psi_{\mu})$, while the electromagnetic multiplet consists of the photon and photino, $(A_{\mu},\lambda)$. In the massless limit, their respective physical helicities are $\pm2$, $\pm3/2$, $\pm1$, and $\pm1/2$ and each multiplet hence contains an equal number of propagating bosonic and fermionic degrees of freedom, representing the minimal field content necessary for investigating a supersymmetric extension of the Gertsenshtein effect. We adopt natural units with $\hbar=c=1$, the metric signature $(+,-,-,-)$, and the reduced Planck mass $M_{\rm Pl}=(8\pi G)^{-1/2}$, and the action can be expressed as
\begin{equation}
S=\int \left(\mathcal{L}_{B}+\mathcal{L}_{F}+\mathcal{L}_{\rm int}+\mathcal{L}_{4f}\right) e \, d^{4}x
\label{eq:action}
\end{equation}
where $e=\sqrt{-g}$ and $\mathcal{L}_{4f}$ denotes the four fermion contributions required by the supergravity completion. The bosonic sector is described by
\begin{equation}
\mathcal{L}_{B}=-\frac{M_{\rm Pl}^{2}}{2}R-\frac{1}{4}F_{\mu\nu}F^{\mu\nu}
\label{eq:bosonicaction}
\end{equation}
where the curvature convention is chosen to give positive kinetic energy for the physical graviton modes, and $F_{\mu\nu}=\partial_{\mu}A_{\nu}-\partial_{\nu}A_{\mu}$. The fermionic kinetic terms are,
\begin{equation}
\mathcal{L}_{F}=-\frac{i}{2}\overline{\psi}_{\mu}\gamma^{\mu\nu\rho}D_{\nu}\psi_{\rho}+\frac{i}{2}\overline{\lambda}\gamma^{\mu}D_{\mu}\lambda
\label{eq:fermionaction}
\end{equation}
where $\psi_{\mu}$ is a Majorana Rarita-Schwinger field, $\lambda$ is a Majorana spinor and $\gamma^{\mu\nu\rho}=\gamma^{[\mu}\gamma^{\nu}\gamma^{\rho]}$. These kinetic terms describe the supersymmetric partners of the gravitational and electromagnetic fields, respectively. But, independently introducing the corresponding fermionic kinetic terms does not suffice to establish local supersymmetry. Promoting supersymmetry from a global to a local symmetry introduces contributions proportional to derivatives of the supersymmetry parameter, requiring a coupling between the gravitino and the supercurrent of the electromagnetic multiplet. The relevant supercurrent here possesses the structure
\begin{equation}
J_{\rm SUSY}^{\mu}\propto F_{\rho\sigma}[\gamma^{\rho},\gamma^{\sigma}]\gamma^{\mu}\lambda
\end{equation}
which gives rise to the interaction
\begin{equation}
\mathcal{L}_{\rm int}=-\frac{i}{8M_{\rm Pl}}\overline{\psi}_{\mu}[\gamma^{\rho},\gamma^{\sigma}]\gamma^{\mu}\lambda F_{\rho\sigma}
\label{eq:interaction}
\end{equation}
up to an overall fermionic phase convention. Equation~\eqref{eq:interaction} constitutes the fundamental interaction underlying the fermionic counterpart of the Gertsenshtein effect. Although the photino is electrically neutral in the Abelian vector multiplet, this nonminimal coupling allows an external electromagnetic field to mediate transitions between photino and gravitino states.
\\

We now consider small fluctuations around a purely bosonic electromagnetic background, expanding the metric and field strength as
\begin{equation}
g_{\mu\nu}=\overline{g}_{\mu\nu}+\frac{2h_{\mu\nu}}{M_{\rm Pl}},\qquad F_{\mu\nu}=\overline{F}_{\mu\nu}+f_{\mu\nu}
\end{equation}
where $f_{\mu\nu}=\partial_{\mu}a_{\nu}-\partial_{\nu}a_{\mu}$ and the background fermionic fields vanish. We work in a local weak curvature approximation, $\overline{g}_{\mu\nu}\simeq\eta_{\mu\nu}$, neglecting magnetic backreaction over the propagation region. Note that this approximation does not imply that a homogeneous magnetic field in Minkowski spacetime constitutes an exact solution of Einstein-Maxwell theory. Expanding Eq.~\eqref{eq:action} to quadratic order gives
\begin{equation}
S^{(2)}=\int d^{4}x\left(\mathcal{L}_{B}^{(2)}+\mathcal{L}_{F}^{(2)}\right)
\label{eq:quadraticaction}
\end{equation}
where the four fermion contributions vanish at this order. Importantly, the quadratic action contains no terms mixing one bosonic and one fermionic fluctuation. The two sectors are hence dynamically independent at the level of linear propagation, despite originating from the same locally supersymmetric action. Consider now the propagation along the $z$ axis in an external magnetic field oriented along the $x$ axis, such that $\overline{F}_{23}=-\overline{F}_{32}=B_{\perp}$. For a generic angle $\vartheta$ between the magnetic field and the propagation direction, $B_{\perp}=B\sin\vartheta$, working in the transverse traceless gauge for gravitational fluctuations and radiation gauge for electromagnetic fluctuations, we get the gravitational polarization tensor as
\begin{equation}
h_{ij}=\frac{1}{\sqrt{2}}\begin{pmatrix}h_{+}&h_{\times}&0\\h_{\times}&-h_{+}&0\\0&0&0\end{pmatrix}
\end{equation}
The bosonic mixing interaction follows from the term
\begin{equation}
\mathcal{L}_{h\gamma}^{(2)}=-\frac{1}{M_{\rm Pl}}h_{\mu\nu}\delta T_{\rm EM}^{\mu\nu}
\end{equation}
where $\delta T_{\rm EM}^{\mu\nu}$ denotes the electromagnetic energy-momentum tensor linear in $f_{\mu\nu}$. Retaining the terms proportional to $\overline{F}_{\mu\nu}f_{\rho\sigma}$, it is easy to check that
\begin{equation}
\mathcal{L}_{h\gamma}^{(2)}=\frac{\sqrt{2}B_{\perp}}{M_{\rm Pl}}\left(h_{\times}\partial_{z}a_{x}-h_{+}\partial_{z}a_{y}\right)
\label{eq:bosonicinteraction}
\end{equation}
Thus, we see that the two independent gravitational polarizations couple to the corresponding electromagnetic polarizations. The transverse magnetic field supplies the directional structure necessary for interconversion between spin-$1$ and spin-$2$ excitations. Defining $C_{B}=\sqrt{2}B_{\perp}/M_{\rm Pl}$, the equations of motion for one polarization channel becomes
\begin{equation}
\Box a_{x}=-C_{B}\partial_{z}h_{\times},\qquad \Box h_{\times}=C_{B}\partial_{z}a_{x}
\end{equation}
with analogous equations for the other polarization. For nearly monochromatic waves of frequency $\omega$, we express the propagating fields as $a_{i}=\mathcal{A}_{i}(z)e^{i\omega(z-t)}$ and $h_{s}=\mathcal{H}_{s}(z)e^{i\omega(z-t)}$. In the WKB approximation \cite{wkb1,wkb2,wkb3,wkb4}, a generic propagation amplitude satisfies,
\begin{equation}
\Box\left[\mathcal{Q}(z)e^{i\omega(z-t)}\right]\simeq-2i\omega\frac{d\mathcal{Q}}{dz}e^{i\omega(z-t)}
\end{equation}
where second derivatives of the slowly varying amplitude have been neglected. Substituting this expression into the coupled wave equations and absorbing the relative polarization dependent phases, we obtain
\begin{equation}
i\frac{d}{dz}\begin{pmatrix}\mathcal{A}\\\mathcal{H}\end{pmatrix}=\begin{pmatrix}0&\Delta_{B}\\\Delta_{B}&0\end{pmatrix}\begin{pmatrix}\mathcal{A}\\\mathcal{H}\end{pmatrix}
\label{eq:bosonicmatrix}
\end{equation}
where we have
\begin{equation}
\Delta_{B}=\frac{B_{\perp}}{\sqrt{2}M_{\rm Pl}}
\label{eq:bosonicdelta}
\end{equation}
The magnetic background induces an off diagonal propagation Hamiltonian, while the identical diagonal terms allow coherent mixing between photons and gravitons. The two physical propagation eigenstates are consequently linear combinations of electromagnetic and gravitational excitations. For a homogeneous magnetic field extending over a distance $L$, the evolution operator associated with Eq.~\eqref{eq:bosonicmatrix} is $U_{B}(L)=\cos(\Delta_{B}L)\mathbb{I}_{2}-i\sin(\Delta_{B}L)\sigma_{1}$. An initially pure photon state hence evolves as
\begin{equation}
\begin{pmatrix}\mathcal{A}(L)\\\mathcal{H}(L)\end{pmatrix}=\begin{pmatrix}\cos(\Delta_{B}L)\\-i\sin(\Delta_{B}L)\end{pmatrix}
\end{equation}
The corresponding conversion probability becomes
\begin{equation}
P_{\gamma\rightarrow h}=\sin^{2}(\Delta_{B}L)\simeq4\pi GB_{\perp}^{2}L^{2}
\label{eq:bosonicprobability}
\end{equation}
where the final expression applies in the weak conversion limit $\Delta_{B}L\ll1$. The inverse process possesses an identical probability, and so, this recovers the conventional Gertsenshtein effect directly from the bosonic sector of Maxwell-Einstein supergravity.
\\

\begin{figure*}[t]
    \centering
    \includegraphics[width=1\linewidth]{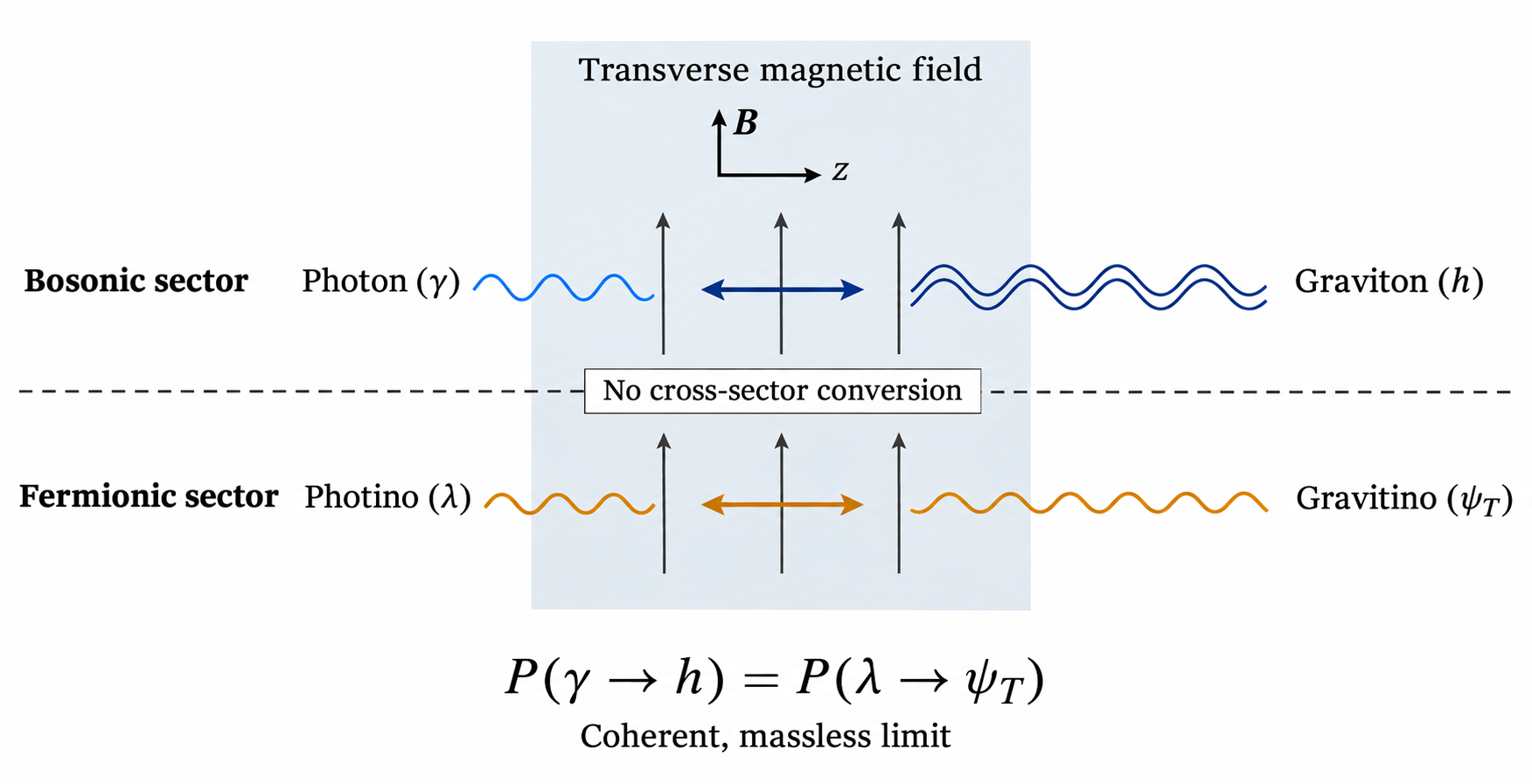} 
    \caption{Schematic illustration of the supersymmetric Gertsenshtein effect. An external transverse magnetic field mediates photon--graviton conversion in the bosonic sector and photino--gravitino conversion in the fermionic sector. Both processes possess identical leading conversion probabilities in the coherent, massless limit. Fermion parity prohibits direct single particle conversion between the two sectors.}
\label{susy_gertsenshtein}
\end{figure*}

Turning to the fermionic sector, the quadratic contribution of Eq.~\eqref{eq:interaction} is
\begin{equation}
\mathcal{L}_{\psi\lambda}^{(2)}=-\frac{i}{8M_{\rm Pl}}\overline{\psi}_{\mu}[\gamma^{\rho},\gamma^{\sigma}]\gamma^{\mu}\lambda\overline{F}_{\rho\sigma}
\label{eq:fermionicinteraction}
\end{equation}
Unlike the bosonic fields, the gravitino carries both a vector and a spinor index and so, to obtain the physical conversion amplitude, it is therefore necessary to project this interaction onto the propagating helicity $3/2$ states. The corresponding free polarization spinors satisfy
\begin{equation}
\gamma^{\mu}U_{\mu}=0,\qquad p^{\mu}U_{\mu}=0,\qquad \slashed{p}U_{\mu}=0
\label{eq:raritaconditions}
\end{equation}
These conditions eliminate unphysical components of the free massless Rarita-Schwinger field. We employ them to evaluate the leading interaction matrix element rather than imposing the free field constraints on the complete interacting gravitino configuration. The physical gravitino polarization can be constructed as
\begin{equation}
U_{\mu}(p,3s/2)=\epsilon_{\mu}^{(s)}(p)u(p,s/2)
\end{equation}
where $s=\pm1$, $\epsilon_{(s)}^{\mu}=(0,1,is,0)/\sqrt{2}$, and $p^{\mu}=(\omega,0,0,\omega)$. Using the gamma matrix identity,
\begin{equation}
[[\gamma^{\rho},\gamma^{\sigma}],\gamma^{\mu}]=4(\eta^{\sigma\mu}\gamma^{\rho}-\eta^{\rho\mu}\gamma^{\sigma})
\end{equation}
together with the gamma traceless condition in Eq.~\eqref{eq:raritaconditions}, one obtains
\begin{equation}
\overline{U}_{\mu}[\gamma^{\rho},\gamma^{\sigma}]\gamma^{\mu}\overline{F}_{\rho\sigma}=-8\overline{U}_{\mu}\overline{F}^{\mu\nu}\gamma_{\nu}
\label{eq:projectedvertex}
\end{equation}
The original supergravity vertex hence reduces upon physical projection, to a contraction between the external electromagnetic field and the fermionic vector current, and this projection is necessary to distinguish the conversion of physical gravitino modes from contributions involving unphysical components of the vector-spinor. Using the spinor normalization $\overline{u}(p,s')\gamma^{\mu}u(p,s)=2p^{\mu}\delta_{s's}$, the transition matrix element becomes
\begin{equation}
\mathcal{V}_{s's}=\frac{2i}{M_{\rm Pl}}\epsilon_{\mu}^{(s')*}\overline{F}^{\mu\nu}p_{\nu}\delta_{s's}
\end{equation}
The Kronecker delta identifies the spinor helicity contributing to each transverse gravitino polarization. Dividing the relativistically normalized matrix element by $2\omega$, the spatial propagation mixing coefficient is
\begin{equation}
\Delta_{F}^{(s)}=\frac{i}{\omega M_{\rm Pl}}\epsilon_{\mu}^{(s)*}\overline{F}^{\mu\nu}p_{\nu}
\end{equation}
For the magnetic configuration under consideration, one finds $|\epsilon_{\mu}^{(s)*}\overline{F}^{\mu\nu}p_{\nu}|=\omega B_{\perp}/\sqrt{2}$. Absorbing the helicity dependent phase into the gravitino amplitude, we consequently find,
\begin{equation}
\Delta_{F}=\frac{B_{\perp}}{\sqrt{2}M_{\rm Pl}}
\label{eq:fermionicdelta}
\end{equation}
Equation~\eqref{eq:fermionicdelta} establishes that the magnetic mixing between photinos and transverse gravitinos possesses precisely the same leading coupling strength as the corresponding bosonic interaction. This correspondence follows directly from the supergravity vertex and its physical helicity projection. Denoting the slowly varying photino and gravitino amplitudes by $\Lambda$ and $\Psi_{T}$, respectively, the corresponding propagation equations become
\begin{equation}
i\frac{d}{dz}\begin{pmatrix}\Lambda\\\Psi_{T}\end{pmatrix}=\begin{pmatrix}0&\Delta_{F}\\\Delta_{F}&0\end{pmatrix}\begin{pmatrix}\Lambda\\\Psi_{T}\end{pmatrix}
\label{eq:fermionicmatrix}
\end{equation}
Following the same diagonalization procedure as in the bosonic sector, we obtain
\begin{equation}
P_{\lambda\rightarrow\psi_{T}}=\sin^{2}(\Delta_{F}L)\simeq4\pi GB_{\perp}^{2}L^{2}
\label{eq:fermionicprobability}
\end{equation}
where the final expression corresponds to weak conversion, with comparing Eqs.~\eqref{eq:bosonicprobability} and \eqref{eq:fermionicprobability} giving us
\begin{equation}
\boxed{P_{\gamma\rightarrow h}=P_{\lambda\rightarrow\psi_{T}}=\sin^{2}\left(\frac{B_{\perp}L}{\sqrt{2}M_{\rm Pl}}\right)}
\label{eq:equalprobabilities}
\end{equation}
in the coherent, massless and nondispersive limit within the prescribed background propagation approximation. This establishes a fermionic counterpart of the Gertsenshtein effect with an identical leading conversion probability. The reverse transitions also possess identical probabilities, demonstrating the correspondence for both the direct and inverse conversion mechanisms, and Figure \ref{susy_gertsenshtein} explains this process illustratively.
However, this correspondence does not require supersymmetry to remain unbroken by the magnetic background. For a purely magnetic configuration with vanishing auxiliary $D$ field, the photino transformation would satisfy $\delta_{\epsilon}\lambda\propto B_{\perp}\gamma^{23}\epsilon$. Since $(\gamma^{23})^{2}=-\mathbb{I}_{4}$, a nonzero magnetic field does not admit a nonvanishing supersymmetry parameter satisfying $\delta_{\epsilon}\lambda=0$. Equation~\eqref{eq:equalprobabilities} is thus a consequence of the interaction structure of the parent supergravity theory in the leading propagation approximation, rather than an exact symmetry of the magnetic background. To investigate deviations from this correspondence, we consider the combined propagation state $\mathcal{X}=(\mathcal{A},\mathcal{H},\Lambda,\Psi_{T})^{T}$, whose evolution is governed by $i\,d\mathcal{X}/dz=\mathcal{M}\mathcal{X}$, with
\begin{equation}
\mathcal{M}=\begin{pmatrix}\Delta_{\gamma}&\Delta_{B}&0&0\\\Delta_{B}&\Delta_{h}&0&0\\0&0&\Delta_{\lambda}&\Delta_{F}\\0&0&\Delta_{F}&\Delta_{\psi}\end{pmatrix}
\label{eq:combinedmatrix}
\end{equation}
where the diagonal contributions incorporate possible masses and dispersion corrections. The block diagonal structure demonstrates that the bosonic and fermionic conversion channels remain independent even when their propagation properties differ. Defining $\mathcal{P}_{F}=(-1)^{N_{F}}$, where $N_{F}$ denotes fermion number modulo two, the interaction Hamiltonian satisfies
\begin{equation}
[H_{\rm int},\mathcal{P}_{F}]=0
\label{eq:fermionparity}
\end{equation}
Consequently, single particle transitions such as $\gamma\rightarrow\lambda$, $\gamma\rightarrow\psi$, $h\rightarrow\lambda$, and $h\rightarrow\psi$ are forbidden in a purely bosonic electromagnetic background. Although the cubic interaction allows for example, $\gamma^{*}\rightarrow\lambda+\psi$ when kinematically accessible, such fermion pair production is distinct from coherent Gertsenshtein conversion. A static magnetic field alone would not supply the energy required for spontaneous production of positive energy particle pairs from a stable vacuum. In a phenomenologically realistic realization of supersymmetry, the mass degeneracy of the supermultiplets is generally lifted, which means that introducing photino and gravitino masses $m_{\lambda}$ and $m_{3/2}$ through an underlying supersymmetry-breaking sector, the corresponding effective mass contributions take the form
\begin{equation}
\mathcal{L}_{\rm mass}=-\frac{m_{\lambda}}{2}\overline{\lambda}\lambda-\frac{m_{3/2}}{2}\overline{\psi}_{\mu}\gamma^{\mu\nu}\psi_{\nu}
\end{equation}
These contributions should be understood as arising from a suitable supersymmetry breaking completion rather than constituting a complete locally supersymmetric theory by themselves. In the relativistic limit, the propagation momenta would satisfy
\begin{equation}
k_{\lambda}\simeq\omega-\frac{m_{\lambda}^{2}}{2\omega},\qquad k_{\psi}\simeq\omega-\frac{m_{3/2}^{2}}{2\omega}
\end{equation}
Including possible effective in medium dispersion contributions $\Pi_{i}$, the relative diagonal propagation terms of the bosonic and fermionic sectors becomes,
\begin{equation}
\delta_{B}=\Delta_{\gamma}-\Delta_{h}=\frac{\Pi_{\gamma}-\Pi_{h}}{2\omega}
\end{equation}
\begin{equation}
\delta_{F}=\Delta_{\lambda}-\Delta_{\psi}=\frac{\Delta m_{F}^{2}+\Pi_{\lambda}-\Pi_{\psi}}{2\omega}
\label{eq:fermionicdispersion}
\end{equation}
where $\Delta m_{F}^{2}=m_{\lambda}^{2}-m_{3/2}^{2}$. Consequently, even if the off-diagonal mixing coefficients remain identical, unequal masses and dispersion corrections can result in substantially different conversion probabilities. For either sector, $i\in\{B,F\}$, diagonalization of its respective propagation matrix gives the oscillation wavenumber and mixing angle
\begin{equation}
\Delta_{{\rm osc},i}=\sqrt{\delta_{i}^{2}+4\Delta_{i}^{2}},\qquad \tan(2\theta_{i})=\frac{2\Delta_{i}}{\delta_{i}}
\end{equation}
where the two propagation eigenvalues differ by $\Delta_{{\rm osc},i}$, the corresponding conversion probability is given by,
\begin{equation}
P_{i}=\frac{4\Delta_{i}^{2}}{\delta_{i}^{2}+4\Delta_{i}^{2}}\sin^{2}\left(\frac{L}{2}\sqrt{\delta_{i}^{2}+4\Delta_{i}^{2}}\right)
\label{eq:generalprobability}
\end{equation}
Note that this is valid for constant, Hermitian propagation matrices. The oscillation wavenumber determines the spatial scale of particle conversion, while the mixing angle sets its maximum possible amplitude. In particular, the conversion amplitude is suppressed when the diagonal splitting becomes substantially larger than the off diagonal mixing coefficient. In the weak conversion regime, Eq.~\eqref{eq:generalprobability} reduces to
\begin{equation}
P_{i}\simeq\Delta_{i}^{2}L^{2}\operatorname{sinc}^{2}\left(\frac{\delta_{i}L}{2}\right)
\label{eq:weakconversion}
\end{equation}
where $\operatorname{sinc}(x)=\sin(x)/x$ is the cardinal sin function and in the absence of medium effects, the fermionic conversion probability becomes
\begin{equation}
\boxed{P_{\lambda\rightarrow\psi_{T}}\simeq4\pi GB_{\perp}^{2}L^{2}\operatorname{sinc}^{2}\left(\frac{\Delta m_{F}^{2}L}{4\omega}\right)}
\label{eq:massiveprobability}
\end{equation}
The squared mass difference introduces a coherence suppression factor absent from massless photon-graviton conversion in vacuum. Thus, even though the transverse fermionic mixing coefficient is unchanged at leading relativistic order, supersymmetry breaking can substantially modify the resulting conversion probability. Defining a characteristic fermionic coherence length as, $L_{{\rm coh},F}=\frac{4\omega}{|\Delta m_{F}^{2}|}$, coherent conversion requires $L\ll L_{{\rm coh},F}$ , which means nearly degenerate superparticles or sufficiently large propagation energies are favorable for fermionic conversion. Conversely, when $|\delta_{F}|\gg2\Delta_{F}$, Eq.~\eqref{eq:generalprobability} implies the upper bound
\begin{equation}
P_{\lambda\rightarrow\psi_{T}}\lesssim\frac{8B_{\perp}^{2}\omega^{2}}{M_{\rm Pl}^{2}(\Delta m_{F}^{2})^{2}}
\end{equation}
in vacuum, which means that substantial supersymmetric mass splittings can suppress fermionic conversion while leaving the conventional Gertsenshtein channel unaffected. In addition, both propagation states must be kinematically accessible, since the relativistic oscillation description ceases to apply when the incoming energy lies below either particle mass. For spatially varying magnetic and dispersive backgrounds, the leading conversion amplitude is obtained by treating the off diagonal mixing terms perturbatively. Up to an overall phase, this gives us,
\begin{equation}
\mathcal{A}_{1\rightarrow2}^{(i)}(L)=-i\int_{0}^{L}dz\,\Delta_{i}(z)e^{-i\int_{0}^{z}dz'\,\delta_{i}(z')}
\end{equation}
and consequently
\begin{equation}
P_{i}(L)\simeq\left|\int_{0}^{L}dz\,\Delta_{i}(z)e^{-i\int_{0}^{z}dz'\,\delta_{i}(z')}\right|^{2}
\label{eq:inhomogeneous}
\end{equation}
In the coherent limit and for a fixed magnetic field direction, both the bosonic and transverse fermionic probabilities reduce to
\begin{equation}
P_{i}(L)\simeq\frac{1}{2M_{\rm Pl}^{2}}\left|\int_{0}^{L}dz\,B_{\perp}(z)\right|^{2}
\end{equation}
The conversion amplitude hence depends on the coherent magnetic field integral along the propagation trajectory. Spatial variations in the relative dispersion can either suppress this accumulation through destructive interference or lead to resonantly enhanced conversion. The resonance conditions for the two sectors are hence given as,
\begin{equation}
\Pi_{\gamma}-\Pi_{h}=0
\end{equation}
\begin{equation}
\Delta m_{F}^{2}+\Pi_{\lambda}-\Pi_{\psi}=0
\label{eq:fermionicresonance}
\end{equation}
The latter demonstrates that a nonzero superparticle mass splitting can, in principle, be compensated by appropriate in medium dispersion corrections. Thus, massive superparticles need not necessarily experience suppressed conversion if their effective propagation eigenvalues become sufficiently matched. For an isolated resonance crossing at $z=z_{\rm res}$, the relative dispersion can locally be approximated as $\delta_{i}(z)\simeq\partial_{z}\delta_{i}|_{z_{\rm res}}(z-z_{\rm res})$. Assuming that the magnetic mixing coefficient varies negligibly across the resonance, the Landau-Zener approximation \cite{lz1,lz2,lz3,lz4} gives us,
\begin{equation}
P_{i}^{\rm res}\simeq1-\exp\left[-\frac{2\pi|\Delta_{i}(z_{\rm res})|^{2}}{|\partial_{z}\delta_{i}|_{z_{\rm res}}}\right]
\label{eq:resonantconversion}
\end{equation}
assuming sufficiently distant initial and final states and negligible absorption. So, either conversion channel can undergo resonant enhancement independently of the other and the realization of these conditions in a specific environment depends on the physical dispersion relations of the participating particles.
\\

An additional distinction between the bosonic and fermionic sectors arises from the longitudinal components of a massive gravitino. In spontaneously broken supergravity, the super Higgs mechanism supplies the additional helicity $1/2$ states through the goldstino. For an effectively vanishing vacuum energy and $F$-term-dominated supersymmetry breaking, the gravitino mass satisfies
\begin{equation}
m_{3/2}=\frac{\mathcal{F}}{\sqrt{3}M_{\rm Pl}}
\label{eq:susybreaking}
\end{equation}
where $\sqrt{\mathcal{F}}$ characterizes the supersymmetry breaking scale. At energies much larger than $m_{3/2}$, the longitudinal gravitino polarization behaves as
\begin{equation}
U_{\mu}(p,\pm1/2)=\sqrt{\frac{2}{3}}\frac{p_{\mu}}{m_{3/2}}u(p,\pm1/2)+\mathcal{O}(1)
\end{equation}
The goldstino equivalence theorem then permits the description of longitudinal gravitino interactions through the goldstino field $\eta_{G}$. The corresponding effective coupling to the supercurrent takes the schematic form $\mathcal{L}_{G}\sim-\partial_{\mu}\overline{\eta}_{G}J_{\rm SUSY}^{\mu}/\mathcal{F}$ 
In theories where the photino acquires a soft mass $m_{\lambda}$, this coupling can be represented through an effective transition dipole interaction,
\begin{equation}
\mathcal{L}_{G\lambda\gamma}\sim\frac{m_{\lambda}}{\mathcal{F}}\overline{\eta}_{G}\sigma^{\mu\nu}\lambda F_{\mu\nu}
\end{equation}
where $\sigma^{\mu\nu}=i[\gamma^{\mu},\gamma^{\nu}]/2$. Parameterizing the model dependent normalization and physical helicity projection through a coefficient $c_{L}$, the effective longitudinal magnetic mixing coefficient scales as
\begin{equation}
\Delta_{L}=c_{L}\frac{m_{\lambda}B_{\perp}}{\mathcal{F}}=\frac{c_{L}}{\sqrt{3}}\frac{m_{\lambda}B_{\perp}}{m_{3/2}M_{\rm Pl}}
\label{eq:longitudinalmixing}
\end{equation}
Unlike the purely transverse interaction, longitudinal gravitino mixing can thus depend sensitively on the hierarchy between the photino and gravitino masses. This enhancement requires a supersymmetry breaking realization in which the effective goldstino transition operator is applicable to the background under consideration. For weak conversion and comparable coherence factors, the relative longitudinal and transverse conversion probabilities approximately satisfy
\begin{equation}
\frac{P_{\lambda\rightarrow\psi_{L}}}{P_{\lambda\rightarrow\psi_{T}}}\simeq\frac{2|c_{L}|^{2}}{3}\frac{m_{\lambda}^{2}}{m_{3/2}^{2}}
\label{eq:longitudinalratio}
\end{equation}
This identifies a possible enhancement of fermionic conversion in broken supergravity. Nevertheless, the same mass hierarchy may introduce a substantial propagation mismatch, resulting in competing enhancement and coherence suppression effects. Note that since the photino can couple to both transverse and longitudinal gravitino modes, their combined evolution may be represented for a simplified helicity channel, through the propagation matrix
\begin{equation}
\mathcal{M}_{F}^{(3)}=\begin{pmatrix}\Delta_{\lambda}&\Delta_{F}&\Delta_{L}\\\Delta_{F}^{*}&\Delta_{\psi,T}&0\\\Delta_{L}^{*}&0&\Delta_{\psi,L}\end{pmatrix}
\label{eq:extendedmatrix}
\end{equation}
where direct mixing between the gravitino helicities has been neglected. In the limit $\Delta_{\psi,T}=\Delta_{\psi,L}$, only a particular linear combination of the gravitino states couples to the photino, with an effective mixing coefficient
\begin{equation}
\Delta_{\rm eff}=\sqrt{|\Delta_{F}|^{2}+|\Delta_{L}|^{2}}
\end{equation}
The remaining orthogonal combination decouples from the photino in this approximation. Hence, the total conversion probability can be obtained from Eq.~\eqref{eq:generalprobability} by replacing $\Delta_{F}$ with $\Delta_{\rm eff}$, rather than treating the two conversion processes as independent at arbitrary mixing strengths. Defining the longitudinal enhancement factor as
\begin{equation}
\mathcal{E}_{F}=1+\frac{2|c_{L}|^{2}}{3}\frac{m_{\lambda}^{2}}{m_{3/2}^{2}}
\label{eq:enhancement}
\end{equation}
the total fermionic conversion probability in the weak conversion approximation becomes
\begin{equation}
P_{\lambda\rightarrow\psi}\simeq4\pi GB_{\perp}^{2}L^{2}\mathcal{E}_{F}\operatorname{sinc}^{2}\left(\frac{\delta_{F}L}{2}\right)
\label{eq:totalfermionicprobability}
\end{equation}
This expression explicitly tells us the two competing effects introduced by supersymmetry breaking. One, the longitudinal enhancement and two, mass induced coherence suppression. Efficient fermionic conversion requires a balance between these effects, rather than simply a large ratio $m_{\lambda}/m_{3/2}$. Note also that the value of $\mathcal{E}_{F}$ depends on the supersymmetry breaking realization and the formal limit $m_{3/2}\rightarrow0$ cannot be taken independently of the validity of the effective goldstino description. Through Eq.~\eqref{eq:susybreaking}, this limit also modifies the supersymmetry breaking scale. In strictly massless supergravity, only the transverse modes are physical and $\mathcal{E}_{F}=1$.
\\

To characterize the relationship between the two conversion channels, we introduce the ratio of their conversion probabilities,
\begin{equation}
\boxed{\mathcal{R}_{P}=\frac{P_{\lambda\rightarrow\psi}}{P_{\gamma\rightarrow h}}\simeq\mathcal{E}_{F}\frac{\operatorname{sinc}^{2}(\delta_{F}L/2)}{\operatorname{sinc}^{2}(\delta_{B}L/2)}}
\label{eq:conversionratio}
\end{equation}
which applies in the weak conversion regime whenever the bosonic conversion probability is nonzero. This relation provides a general characterization of the circumstances under which the bosonic and fermionic Gertsenshtein effects exhibit comparable or substantially different strengths. When both sectors remain coherent, $|\delta_{B}|L,|\delta_{F}|L\ll1$, and longitudinal enhancement is absent, we obtain
\begin{equation}
\mathcal{R}_{P}\simeq1
\end{equation}
This corresponds to the idealized supersymmetric conversion regime, wherein ordinary particles and their superpartners undergo conversion with approximately equal probabilities. However, comparable actual production rates additionally require comparable initial particle populations. Conversely, when $|\delta_{B}|L\ll1$ and $|\delta_{F}|L\gg1$, the fermionic process can be considerably suppressed,
\begin{equation}
\mathcal{R}_{P}\simeq\mathcal{E}_{F}\operatorname{sinc}^{2}\left(\frac{\delta_{F}L}{2}\right)\ll1
\end{equation}
provided that coherence suppression dominates over longitudinal enhancement. In this regime, photon-graviton conversion may remain appreciable while photino-gravitino conversion becomes negligible. Such a situation can arise from substantial superparticle mass splittings or from different interactions with the surrounding medium. Finally, when $|\delta_{F}|L\ll1$ and $|\delta_{B}|L\gg1$, we would obtain
\begin{equation}
\mathcal{R}_{P}\simeq\frac{\mathcal{E}_{F}}{\operatorname{sinc}^{2}(\delta_{B}L/2)}\gg1
\end{equation}
corresponding to fermionic conversion dominating over its bosonic counterpart. This can occur when the fermionic states remain coherently matched while the bosonic states experience strong dispersion induced suppression. A sufficiently enhanced longitudinal interaction may further increase this disparity. It is also possible for the bosonic conversion probability to vanish at an oscillation node satisfying $L\sqrt{\delta_{B}^{2}+4\Delta_{B}^{2}}=2n\pi$, where $n$ is an integer. On the other hand, if the corresponding fermionic oscillation wavenumber differs the fermionic conversion probability need not vanish simultaneously. Consequently nonzero fermionic conversion can, in principle, occur in the absence of net bosonic conversion, although such exact oscillation nodes are sensitive to variations in the frequency, background field strength and propagation length.
\\

Furthermore, equality of conversion probabilities does not necessarily imply equal production of gravitons and gravitinos. Let $N_{\gamma}^{(0)}$, $N_{h}^{(0)}$, $N_{\lambda}^{(0)}$ and $N_{\psi}^{(0)}$ denote the initial particle populations in corresponding energy and polarization channels. For incoherent initial populations and lossless two state propagation, the outgoing gravitational particle populations are given by $N_{h}(L)=P_{B}N_{\gamma}^{(0)}+(1-P_{B})N_{h}^{(0)}$ and $N_{\psi}(L)=P_{F}N_{\lambda}^{(0)}+(1-P_{F})N_{\psi}^{(0)}$, where $P_{F}$ denotes the transverse fermionic conversion probability. Accounting for both forward and inverse conversion processes, the net changes in the respective populations are,
\begin{equation}
\Delta N_{h}=P_{B}\left(N_{\gamma}^{(0)}-N_{h}^{(0)}\right), \qquad
\Delta N_{\psi}=P_{F}\left(N_{\lambda}^{(0)}-N_{\psi}^{(0)}\right)
\label{eq:netproduction}
\end{equation}
Hence, even a nonzero conversion probability need not produce a net change in the population if the initial abundances of the participating species are equal. For initially vanishing graviton and gravitino populations, the relative production, provided $N_h(L)\neq 0$, reduces to
\begin{equation}
\frac{N_{\psi}(L)}{N_{h}(L)}=\frac{N_{\lambda}^{(0)}}{N_{\gamma}^{(0)}}\frac{P_{F}}{P_{B}}
\label{eq:productionratio}
\end{equation}
Thus, equal conversion probabilities give comparable graviton and gravitino abundances only when the initial photon and photino populations are themselves comparable. This relation also extends to total gravitino production upon replacing $P_{F}$ with the total photino-gravitino conversion probability. 
\\

Our results establish a fermionic counterpart of the Gertsenshtein effect within Maxwell-Einstein supergravity. In the coherent massless limit, transverse photino-gravitino and photon-graviton conversion possess identical leading probabilities, although the two processes remain dynamically independent. Supersymmetric mass splittings, distinct dispersion relations, resonant conversion, and possible longitudinal gravitino enhancement can subsequently break this correspondence, allowing either sector to dominate. The Gertsenshtein effect therefore admits a supersymmetric extension without necessarily requiring simultaneous conversion of ordinary particles and their superpartners. These findings provide a framework for investigating magnetic conversion as a probe of the propagation and interactions of the supersymmetric sector.

\textbf{Acknowledgements}: Author's work was supported in part by the Vanderbilt Discovery Doctoral Fellowship. The author would also like to thank Alfredo Gurrola, Robert J. Scherrer, Abraham Loeb and Meet Vyas for helpful discussions.
\bibliography{apssamp}

\bibliographystyle{apsrev4-2}
\end{document}